\documentclass[intlimits,twoside,a4paper]{article}
\usepackage[utf8]{inputenc}
\usepackage{subcaption}
\usepackage[eqsecnum]{cmpj3}

\usepackage{bm}

\issue{2026}{29}{4}{43503}
\doinumber{10.5488/CMP.29.43503}

\title[Quantum Fisher information in rotating fractional-statistics systems]%
{Quantum Fisher information in rotating fractional-statistics systems}
\author[A. Rovenchak, N. Mykhailyshyn]{A. Rovenchak\orcid{0000-0002-0452-6873}\thanks{Corresponding author: \email{andrij.rovenchak@lnu.edu.ua}.},
N. Mykhailyshyn\orcid{0009-0007-0187-3478}}
\address{
Professor Ivan Vakarchuk Department for Theoretical Physics, Ivan Franko National University of Lviv, Ukraine
}

\date{Received 5 September 2026; revised 29 October 2026; accepted 30 October 2026; published 30 December 2026}

\begin{document}

\maketitle

\begin{abstract}
We investigate the metrological potential of rotating quantum gases governed by intermediate Gentile statistics for rotation sensing. 
By exploiting the spatial isotropy of a harmonic trap, we show that the quantum Fisher information for uniform rotation reduces entirely to the thermal variance of the total angular momentum. 
Evaluating systems with a constrained maximum occupancy, we find that pure fermions maximize measurement sensitivity at slow rotations due to spatial expansion driven by the Pauli exclusion principle. 
However, as centrifugal forces flatten the trapping potential in the fast-rotation regime, massive macroscopic degeneracy emerges. 
In this limit, a metrological optimum occurs where intermediate statistics vastly outperforms both standard fermions and bosons by maximizing population fluctuations across near-degenerate energy levels. 
These findings highlight the potential of engineered interacting many-body systems as highly sensitive quantum gyroscopes.
%
%
\printkeywords
%
\end{abstract}

\section{Introduction}
The mathematical framework for quantifying the information content of a statistical distribution begins with the pioneering work of Fisher, who introduced a metric to define the sensitivity of a probability distribution to an unknown parameter \cite{Fisher1922,Fisher1925}. 
In quantum mechanics, non-commuting operators require an extension of this approach. 
Helstrom introduced the Symmetric Logarithmic Derivative (SLD) to derive the fundamental quantum limits of measurement precision \cite{Helstrom1967, Helstrom1976}.
This framework was later reinterpreted by Braunstein and Caves, establishing the modern formulation of the Quantum Fisher Information (QFI) and the Quantum Cram\'{e}r--Rao Bound \cite{Cramer1946,Rao1945,Braunstein1994}. 
Beyond parameter estimation, the QFI is widely used to analyze the macroscopic properties of many-body quantum systems \cite{Hauke2016,Pezze2018}. 
When a parameter is encoded in a thermal Gibbs state and its generator commutes with the stationary Hamiltonian, the QFI reduces to the classical variance of that generator, scaled by the square of the inverse temperature \cite{Marzolino2013}. Consequently, the QFI can detect structural shifts, level crossings, and shell-filling boundaries in quantum gases strictly through thermal fluctuations.

For quantum rotation sensing, the QFI establishes the precision limits of a quantum gyroscope. 
Uniform rotation introduces a coupling between the reference frame and the angular momentum of the particles. 
For a two-dimensional isotropic harmonic trap rotating at angular frequency $\Omega$, the Hamiltonian in the rotating frame is $\hat{H}(\Omega)=\hat{H}_{0}-\Omega\hat{L}_{z}$ \cite{Fetter2009}, where $\hat{H}_{0}$ corresponds to the stationary trap potential and $\hat{L}_{z}$ is the total angular momentum operator along the rotation axis. 
As $\Omega$ increases, the outward centrifugal potential counteracts the quadratic confinement of the trap \cite{Fetter2009, Cooper2008}. 
In the fast-rotation limit ($\Omega \to \omega$), the effective potential flattens, and the system enters the Lowest Landau Level (LLL) regime~\cite{Cooper2008}. 
Here, states with different angular momentum quantum numbers $m$ become nearly degenerate, causing thermal particle populations to fluctuate strongly in response to small changes in $\Omega$.

While the metrological properties of standard Fermi seas and Bose--Einstein condensates are well documented \cite{Pezze2018}, systems exhibiting fractional statistics (also called intermediate, non-standard, or even exotic) present distinct thermodynamic behaviors. 
It is important to emphasize that such types of statistics do not represent a fundamental quantum property on par with Bose or Fermi statistics; rather, they arise as an effective description of complex many-body systems \cite{Wilczek1982}. 
Gentile statistics, proposed back in 1940, introduces a constraint where a single quantum state can accommodate a maximum of $M$ particles, interpolating between the strict Pauli exclusion principle ($M=1$) and unrestricted Bose statistics ($M \to \infty$) \cite{Gentile1940}. 
This restriction serves as a phenomenological model for systems where strong on-site interactions or geometric constraints energetically penalize over-occupation{,
such as bosons in optical lattices with large on-site repulsion \cite{Jaksch1998,Bloch2008}, magnons in the Heisenberg magnetic system \cite{Dai2009}, collective excitations in Rydberg superatoms restricted by the dipole blockade \cite{Saffman2010,Magro2026}, and highly confined excitonic systems limited by Pauli blocking and phase-space filling \cite{SchmittRink1985}}. 
Thermodynamically, systems obeying Gentile statistics exhibit fermion-like behavior in the low-temperature limit --- forming a degenerate state analogous to a Fermi sea --- while retaining a bosonic nature at high temperatures~\cite{Khare2005}. 
Consequently, intermediate values of $M$ allow the system to avoid a complete spatial localization at the trap center while maintaining much more population flexibility than a fully locked Fermi surface. 
Various physical setups where such effective Gentile statistics emerge are detailed in \cite{Selvi2015,Shen2022}. 
The thermodynamic properties of such trapped intermediate-statistics systems under uniform rotation were studied in our recent paper \cite{Mykhailyshyn2025}.
Continuing this research, the present work focuses on a previously unexamined aspect of these rotating configurations: their capacity for quantum parameter estimation as quantified by the quantum Fisher information.

The paper is organized as follows. 
Section~\ref{sec:Theory} reviews the theoretical framework of classical and quantum Fisher information. 
Section~\ref{sec:QFI-rotating} derives the analytical expression for the QFI in a rotating harmonic trap, formulating it directly in terms of total angular momentum fluctuations. 
Section~\ref{sec:Model} details the derivation of the occupation-number variance under Gentile statistics. 
Section~\ref{sec:Results} presents a systematic numerical investigation of the QFI, mapping its dependence on temperature, rotation frequency, and the maximum occupancy parameter $M$. 
Finally, section~\ref{sec:Conclusions} provides a summary of our main findings and concluding remarks.

\section{Theoretical framework}
\label{sec:Theory}

Classical Fisher information (CFI) quantifies the amount of information that an observable random variable $X$ carries about an unknown parameter $\theta$. 
Central to the theory of statistical parameter estimation, it measures the sensitivity of a probability distribution $p(x\vert{}\theta)$ to changes in $\theta$.
For a discrete random variable, it is defined as:
\begin{align}\label{eq:CFI-def}
I_X(\theta) = \sum_{x \in \mathcal{X}} p(x\vert{}\theta) \left( \frac{\partial}{\partial\theta} \ln p(x\vert{}\theta) \right)^2,
\end{align}
where $x$ is a specific outcome and $\mathcal{X}$ is the sample space. 
For a continuous random variable, the summation is replaced by an integral over $\mathcal{X}$.

Fisher information is an additive quantity; for $n$ independent and identically distributed observations, the total information is $n I_X(\theta)$. 
The classical Cram\'{e}r--Rao bound establishes the fundamental lower limit on the precision of any unbiased estimator $\hat{\theta}$, stating that its variance is bounded from below by the inverse of the Fisher information:
\begin{align}
    \mathrm{Var} [ \hat{\theta} (x) ] \geqslant \frac{1}{I_X (\theta)}.
\end{align}

The quantum Fisher information (QFI) generalizes the concept of CFI to quantum systems, replacing classical probability distributions with a parameter-dependent density matrix $\hat{\rho}(\theta)$ satisfying~$\mathop{\rm Tr}[\hat{\rho}(\theta)]=1$. 
To account for the non-commuting nature of quantum operators, the classical logarithmic derivative is replaced by the symmetric logarithmic derivative (SLD) operator $\hat{\Lambda}_{\theta}$, which is implicitly defined through the relation:
\begin{align}\label{eq:Lambda-def}
    \frac{\mathrm{\partial}}{\mathrm{\partial} \theta} \hat\rho(\theta)= \frac{1}{2} \left( \hat\rho(\theta) \hat \Lambda_\theta + \hat \Lambda_\theta \hat\rho(\theta) \right).
\end{align}
This definition was introduced in the seminal work by Braunstein and Caves \cite{Braunstein1994}, who established that the QFI, expressed as 
\begin{align}\label{eq:QFI-def}
    \mathcal{F}_{\theta} = \mathop{\rm Tr}\left[ \hat{\rho}(\theta) \hat{\Lambda}_{\theta}^2 \right],
\end{align}
provides the ultimate precision limit for any locally unbiased quantum estimator $\hat{\theta}$. 
Analogous to the classical case, the variance of this estimator is bounded from below by the quantum Cram\'{e}r--Rao bound:
\begin{equation}
\mathrm{Var}[\hat{\theta} (x)] \geqslant 
\frac{1}{\mathcal{F}_{\theta}}.
\end{equation}
The mathematical uniqueness of this formulation was demonstrated by Petz, who showed that the SLD-based QFI represents the minimal metric within a broader family of valid quantum Fisher information~\cite{Petz2011}.

For parameters encoded in thermal Gibbs states, the QFI is particularly tractable \cite{Hauke2016}.
Recent work by Pintos {et al.} \cite{Pintos2024} establishes rigorous upper and lower bounds on optimal estimation precision for such systems, identifying the degree of noncommutativity between the parameter generator and the stationary Hamiltonian as a primary factor in determining metrological sensitivity. 
This framework demonstrates that when the generator commutes with the stationary Hamiltonian, the information content simplifies, providing a foundational justification for the variance-based metrics employed in the present work.

Beyond its foundational role in parameter estimation, the QFI serves as a versatile tool across various domains of physics. 
It acts as an entanglement witness in many-body systems \cite{Apellaniz2017}, characterizes dynamical phase transitions in open quantum systems \cite{Parlato2025}, and quantifies macroscopic symmetry breaking~\cite{Yamashika2025}. 
The formalism has also been extended to demonstrate rotation-sensing enhancements in chaotic systems~\cite{Fiderer2018} and to estimate spacetime parameters like the mass or spin of black holes \cite{Patterson2025}.

\section{QFI for a system in a rotating frame}
\label{sec:QFI-rotating}

To evaluate the precision limits of a quantum gyroscope, we consider a two-dimensional gas of non-interacting particles confined in an isotropic harmonic trap.
In a frame of reference rotating with a uniform angular frequency $\Omega$ around the $z$-axis, the single-particle Hamiltonian  reads
\begin{align}
\hat H(\Omega) = \hat H_0 - \Omega \hat L_z ,
\label{eq:H_rot}
\end{align}
where $\hat{H}_0$ represents the stationary harmonic trap Hamiltonian and $\hat{L}_z$ is the total angular momentum operator along the rotation axis. 
Since the trapping potential is spatially isotropic, the stationary Hamiltonian commutes with the angular momentum operator, $[\hat{H}_0, \hat{L}_z] = 0$. 
Consequently, $\hat{H}(\Omega)$ and $\hat{L}_z$ share a common set of eigenstates that are independent of the parameter $\Omega$.

We assume the system is in thermal equilibrium, described by the thermal Gibbs state:
\begin{align}
\hat{\rho}_\Omega = \frac{1}{Z(\Omega)} \re^{-\beta \hat{H}(\Omega)},
\end{align}
where $\beta = (k_{\rm B} T)^{-1}$ is the inverse temperature and 
\begin{align}
    Z(\Omega) = \mathop{\rm Tr}[\re^{-\beta \hat{H}(\Omega)}]
\end{align}
is the partition function.
We further use the same units for both energy and temperature, so that Boltzmann's constant $k_{\rm B} = 1$.

To determine the metrological sensitivity to the rotation frequency $\Omega$, we must evaluate the QFI $\mathcal{F}_\Omega$ and hence the SLD operator $\hat{\Lambda}_\Omega$. 

Since the Hamiltonian $\hat{H}_0$ and the angular momentum operator $\hat{L}_z$ commute, the density matrix commutes with both its generator and its own derivative with respect to $\Omega$.
To find the SLD operator $\hat{\Lambda}_\Omega$, we first compute the standard partial derivative of the density matrix:
\begin{align}
\frac{\partial \hat{\rho}_\Omega}{\partial \Omega} = \frac{\partial}{\partial \Omega} \left( \frac{\re^{-\beta(\hat{H}_0 - \Omega \hat{L}_z)}}{Z} \right).
\end{align}
Applying the quotient rule and using the fact that all operators in the exponent commute, we obtain:
\begin{align}
\frac{\partial \hat{\rho}_\Omega}{\partial \Omega} = \frac{\beta \hat{L}_z \re^{-\beta(\hat{H}_0 - \Omega \hat{L}_z)}}{Z} - \frac{\re^{-\beta(\hat{H}_0 - \Omega \hat{L}_z)}}{Z^2} \frac{\partial Z}{\partial \Omega}.
\end{align}
The derivative of the partition function is simply 
$\partial Z / \partial \Omega = \beta \mathrm{Tr}[ \hat{L}_z \re^{-\beta(\hat{H}_0 - \Omega \hat{L}_z)} ] = \beta Z \langle \hat{L}_z \rangle$. 
Substituting this back into the equation yields:
\begin{align}
\frac{\partial \hat{\rho}_\Omega}{\partial \Omega} = \beta \hat{L}_z \hat{\rho}_\Omega - \beta \langle \hat{L}_z \rangle \hat{\rho}_\Omega = \beta \left( \hat{L}_z - \langle \hat{L}_z \rangle \right) \hat{\rho}_\Omega.
\end{align}

By definition, the SLD operator $\hat{\Lambda}_\Omega$ satisfies the equation:
\begin{align}
\frac{\partial \hat{\rho}_\Omega}{\partial \Omega} = \frac{1}{2} \left( \hat{\Lambda}_\Omega \hat{\rho}_\Omega + \hat{\rho}_\Omega \hat{\Lambda}_\Omega \right).
\end{align}
Since $[\hat{\rho}_\Omega, \hat{L}_z] = 0$, the SLD must also commute with the density matrix. 
The anti-commutator therefore simplifies to $\hat{\Lambda}_\Omega \hat{\rho}_\Omega$. 
Equating this to our calculated derivative, we easily identify the exact form of the SLD:
\begin{align}
\hat{\Lambda}_\Omega \hat{\rho}_\Omega = \beta \left( \hat{L}_z - \langle \hat{L}_z \rangle \right) \hat{\rho}_\Omega,
\end{align}
hence
\begin{align}
\hat{\Lambda}_\Omega = \beta \left( \hat{L}_z - \langle \hat{L}_z \rangle \right).
\end{align}

Finally, we substitute this SLD into the standard definition of the QFI \eqref{eq:QFI-def}:
\begin{align}
\mathcal{F}_\Omega = 
\mathrm{Tr}\left[\hat\rho_\Omega\,\hat \Lambda_\Omega^2\right] =
\mathrm{Tr}\left[ \hat{\rho}_\Omega \beta^2 \left( \hat{L}_z - \langle \hat{L}_z \rangle \right)^2 \right].
\end{align}
Since the trace over the density matrix simply yields the expectation value of the enclosed operator, the QFI reduces entirely to the classical statistical fluctuations of the total angular momentum scaled by the square of the inverse temperature (see, e.g., \cite{Marzolino2013}):
\begin{align}
    \mathcal{F}_\Omega = \beta^2 \left( \langle \hat{L}_z^2 \rangle - \langle \hat{L}_z \rangle^2 \right) = \beta^2 \mathrm{Var}(\hat{L}_z).
    \label{eq:QFI_general}
\end{align}
Thus, the quantum metrological sensitivity to uniform rotation is governed by thermal fluctuations of the total angular momentum.

\section{Statistical model: occupancy fluctuations in Gentile systems}
\label{sec:Model}

For a noninteracting system in the grand-canonical ensemble, the total angular momentum can be written as
\begin{equation}
\hat L_z = \sum_\alpha m_\alpha \hat n_\alpha ,
\end{equation}
where $\alpha$ labels single-particle eigenstates, $m_\alpha$ is the
corresponding angular-momentum quantum number, and $\hat n_\alpha$ is the occupation-number operator of the mode $\alpha$.

Since different modes are statistically independent, the variance factorizes, leading to
\begin{equation}
\mathrm{Var}(\hat L_z)
= \sum_\alpha m_\alpha^2\, \mathrm{Var}(n_\alpha),
\end{equation}
and therefore
\begin{equation}
\mathcal{F}_\Omega
= \beta^2 \sum_\alpha m_\alpha^2\, \mathrm{Var}(n_\alpha).
\label{eq:QFI_modes}
\end{equation}

Equation~\eqref{eq:QFI_modes} shows explicitly that the QFI for rotation estimation is determined by the occupation-number fluctuations of single-particle states weighted by the square of their angular momentum.
The specific quantum statistics (Fermi, Bose, or Gentile) enter solely through the
variance $\mathrm{Var}(n_\alpha)$ of the occupation numbers.

The variance of the occupation numbers is defined in a standard way as
\begin{equation}
    \mathrm{Var}(n_\alpha) = \left( \langle n_\alpha ^2 \rangle - \langle n_\alpha \rangle ^2 \right).
\end{equation}
The average values in the grand canonical ensemble can be obtained using the grand partition function~$\Xi$:
\begin{align}
    \langle n_\alpha  \rangle = - T \frac{\mathrm{\partial}}{\mathrm{\partial} \varepsilon_\alpha} \ln{\Xi},
\qquad
\langle n_\alpha ^2 \rangle =  T^2 \left( \frac{\mathrm{\partial^2}}{\mathrm{\partial} \varepsilon_\alpha ^2} \ln{\Xi} + \left( \frac{\mathrm{\partial}}{\mathrm{\partial} \varepsilon_\alpha} \ln{\Xi} \right)^2 \right).
\end{align}
This gives the general relationship
\begin{equation}
    \mathrm{Var}(n_\alpha) = - T 
    \frac{\mathrm{\partial}}{\mathrm{\partial} \varepsilon_\alpha} \langle n_\alpha \rangle.
\end{equation}

For Gentile statistics, in which the maximum state occupation is limited to the value $M$, the average occupation numbers have the form
\begin{equation}
    \langle n_\alpha  \rangle = \frac{1}{z^{-1} \re^{\varepsilon_\alpha \beta} - 1} -  \frac{M+1}{z^{-(M+1)} \re^{(M+1) \varepsilon_\alpha \beta} -1},
\end{equation}
where $z$ is the fugacity linked to the chemical potential $\mu$ by $z=e^{\beta\mu}$. 

Substituting this expression into the general formula for variance, we obtain the exact analytical expression:
\begin{equation}\label{eq:var_n}
    \mathrm{Var}(n_\alpha) = \frac{z^{-1} \re^{\varepsilon_\alpha \beta}}{(z^{-1} \re^{\varepsilon_\alpha \beta} - 1)^2} - (M+1)^2 \frac{ z^{-(M+1)} \re^{(M+1) \varepsilon_\alpha \beta}}{(z^{-(M+1)} \re^{(M+1) \varepsilon_\alpha \beta} - 1)^2}.
\end{equation}

Next, we consider the known limiting cases.

For $M = 1$, we obtain the variance for the Fermi system:
\begin{equation}
    \mathrm{Var}(n_\alpha) = \frac{z^{-1} \re^{\varepsilon_\alpha \beta}}{(z^{-1} \re^{\varepsilon_\alpha \beta} + 1)^2} =
    \langle n_\alpha\rangle
    \left(
    1 - \langle n_\alpha\rangle
    \right).
\end{equation}

In the limit of $M \to \infty$, the second term in equation~\eqref{eq:var_n} vanishes, and the Bose limit is:
\begin{equation}
    \mathrm{Var}(n_\alpha) = \frac{z^{-1} \re^{\varepsilon_\alpha \beta}}{(z^{-1} \re^{\varepsilon_\alpha \beta} - 1)^2}  =
    \langle n_\alpha\rangle
    \left(
    1 + \langle n_\alpha\rangle
    \right).
\end{equation}

For a 2D system of particles confined in a harmonic potential under uniform rotation, the single-particle excitation spectrum is given by
\begin{align}
    \varepsilon_{n_r,m}
    = \hbar\omega(2n_r+|m|+1) - \hbar\Omega m.
\end{align}
Here, $\omega$ is the trapping frequency, such that the trapping potential for a particle of mass $\mu$ is
\begin{align}
    U(r) = \frac{\mu\omega^2r^2}{2}
    = \frac{\mu\omega^2}{2} \left(x^2 + y^2\right),
\end{align}
and $\Omega$ is the angular rotation frequency.

Fugacity $z = z(N,T)$ is obtained by solving
\begin{align}
    N = \sum_\alpha
    \langle n_\alpha\rangle
    =
    \sum_\alpha \left[
    \frac{1}{z^{-1} \re^{\varepsilon_\alpha \beta} - 1} 
    - \frac{(M+1)}{z^{-(M+1)} \re^{(M+1) \varepsilon_\alpha \beta} - 1}
    \right],
\end{align}
where each mode $\alpha = (n_r, m)$.
We can then obtain the QFI by computing the following explicit expression:
\begin{equation}
\mathcal{F}_\Omega
= \beta^2 \sum_\alpha m^2\, \left[
\frac{z^{-1} \re^{\varepsilon_\alpha \beta}}{(z^{-1} \re^{\varepsilon_\alpha \beta} - 1)^2} - (M+1)^2 \frac{ z^{-(M+1)} \re^{(M+1) \varepsilon_\alpha \beta}}{(z^{-(M+1)} \re^{(M+1) \varepsilon_\alpha \beta} - 1)^2}
\right].
\label{eq:QFI_Gentile}
\end{equation}

In the context of a rotating many-body system, the QFI serves as a rigorous metric for establishing the ultimate precision limits of rotation sensing.
By mapping the QFI across different statistics parameters $M$ and rotation frequencies $\Omega$, we can identify the specific physical configurations that transform a quantum system into an optimal ``quantum gyroscope''.
The uncertainty $\delta\Omega$ is determined by the quantum Cram\'{e}r--Rao bound~\cite{Braunstein1994}:
\begin{align}
\delta \Omega \geqslant \frac{1}{\sqrt{\mathcal{F}_\Omega}}.
\end{align}
This approach leverages the fundamental relationship between the statistical fluctuations of a state and its susceptibility to parameter shifts.

\section{Numerical results and discussion}
\label{sec:Results}

To systematically evaluate the metrological limits of the rotating system, the respective equations were solved numerically to maintain a fixed total particle number of $N = 1000$. 
The calculations were performed over a finite yet sufficiently large domain of quantum numbers $(n_r, m)$ to ensure the proper convergence of the fugacity $z$ and the associated thermodynamic sums. 
Throughout this section, the trap frequency $\omega$ is set to unity, and the inverse temperature $\beta = 1/T$ is expressed in natural units of $(\hbar\omega)^{-1}$.

To provide a clear comparative baseline across different rotational regimes, the plotted ``Normalized QFI'' is presented relative to the standard fermionic limit. 
Specifically, the QFI for a given Gentile parameter $M$ is divided by the QFI of a pure Fermi gas ($M=1$) at that exact same temperature and rotation frequency.

The QFI was computed across a wide parameter space spanning these varying inverse temperatures~$\beta$, rotation frequencies $\Omega$, and the Gentile statistics parameter $M$. 
The sensitivity of the system to rotation exhibits a complex dependence on these variables, revealing a fundamental shift in the metrological landscape as the system transitions from a slow-rotation regime to the fast-rotation limit near the trap frequency $(\Omega \to \omega)$.
\begin{figure}[!t]
	\centering
	\begin{subfigure}{0.42\textwidth}
		\centering
		\includegraphics[width=\linewidth]{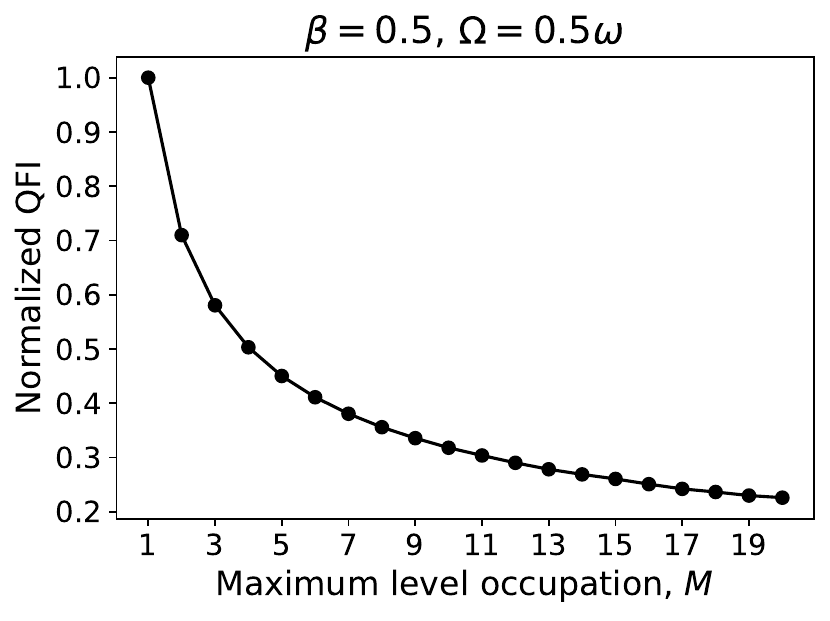}
		\caption{}
		\label{fig:0.5_0.5}
	\end{subfigure}\hfill
	\begin{subfigure}{0.42\textwidth}
		\centering
		\includegraphics[width=\linewidth]{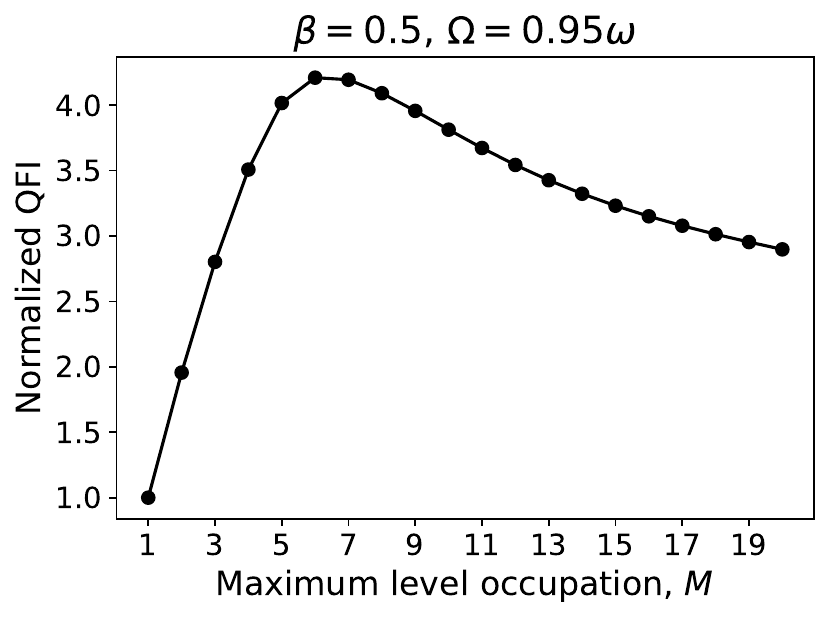}
		\caption{}
		\label{fig:0.5_0.95}
	\end{subfigure}
	
	\bigskip
	\begin{subfigure}{0.42\textwidth}
		\centering
		\includegraphics[width=\linewidth]{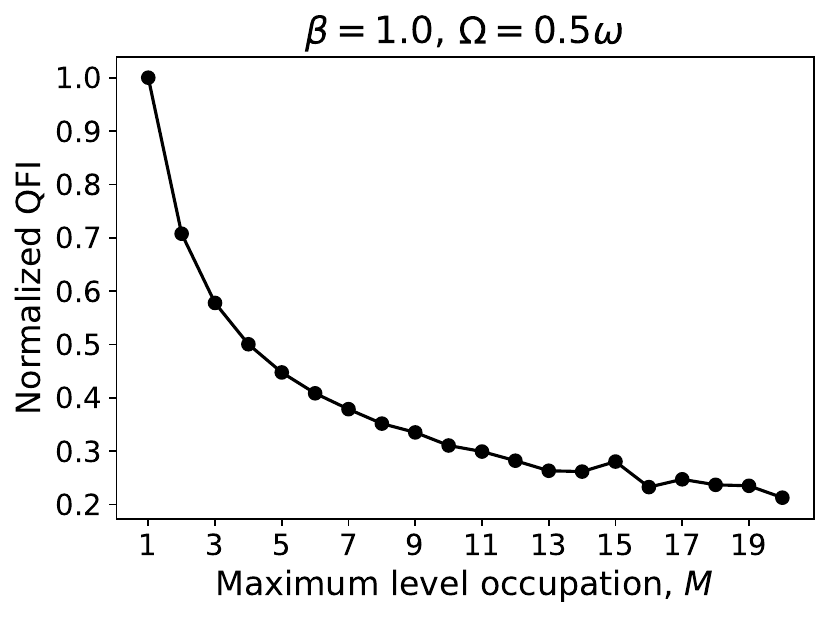}
		\caption{}
		\label{fig:1.0_0.5}
	\end{subfigure}\hfill
	\begin{subfigure}{0.42\textwidth}
		\centering
		\includegraphics[width=\linewidth]{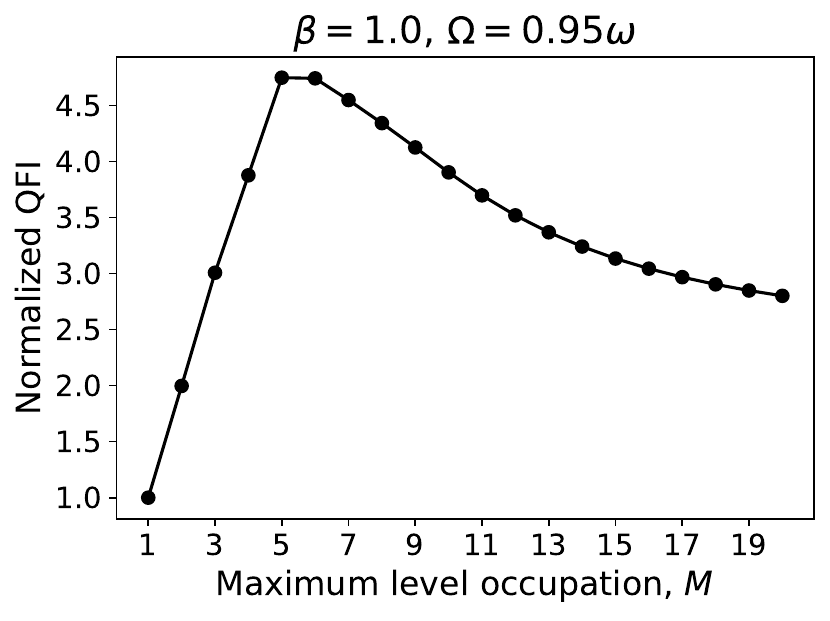}
		\caption{}
		\label{fig:1.0_0.95}
	\end{subfigure}
	\caption{
		Dependence of the QFI $\mathcal{F}_\Omega$ on the Gentile statistics parameter $M$ at various values of inverse temperature $\beta$ and rotation frequency $\Omega$.
	}
	\label{fig:fisher_fix_beta_omega}
\end{figure}

Consequently, as the Gentile parameter $M$ increases --- thus relaxing the exclusion principle --- the system softens, allowing particles to migrate toward the lower-energy states near the trap center.
This generally results in a monotonous drop in the QFI, as the majority of the population occupies low-$m$ states that are far less sensitive to shifts in $\Omega$.
\begin{figure}[!t]
	\centering
	\begin{subfigure}{0.48\textwidth}
		\centering
		\includegraphics[width=\linewidth]{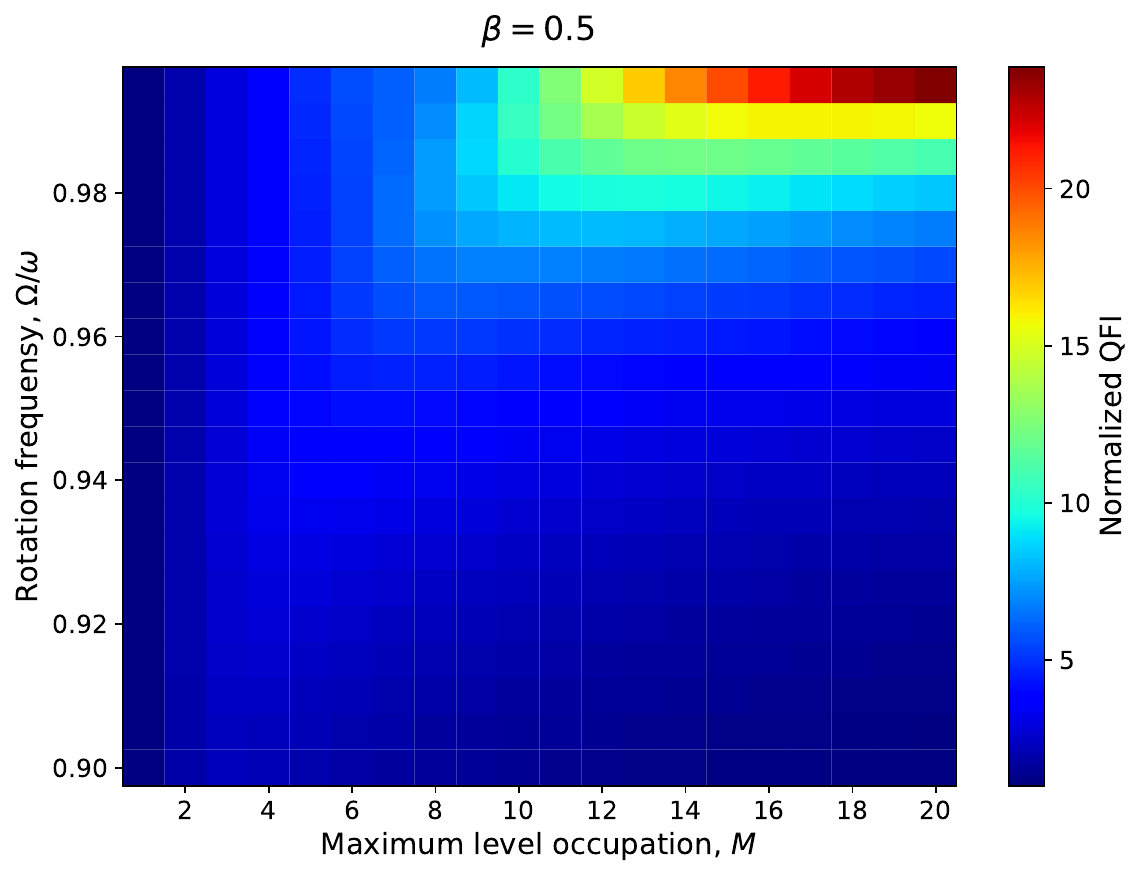}
		\caption{}
		\label{fig:qfi_beta_05}
	\end{subfigure}\hfill
	\begin{subfigure}{0.48\textwidth}
		\centering
		\includegraphics[width=\linewidth]{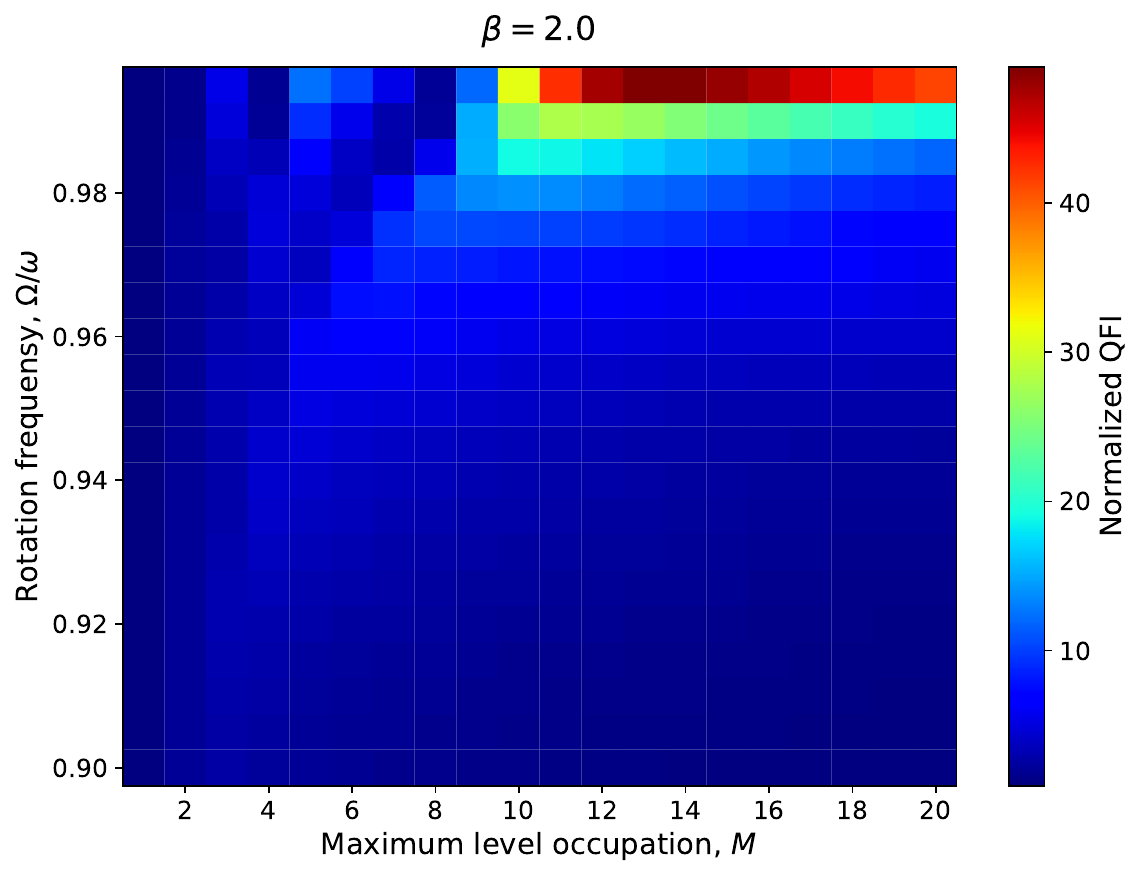}
		\caption{}
		\label{fig:qfi_beta_2}
	\end{subfigure}
	\caption{(Colour online) 
		Dependence of the QFI $\mathcal{F}_\Omega$ on the rotation frequency $\Omega$ and the statistics parameter $M$ at various values of temperature.
	}
	\label{fig:fisher_fix_beta}
\end{figure}

\subsection{The slow-rotation regime}

At moderate rotation frequencies, such as $\Omega = 0.5\omega$ (see figure~\ref{fig:0.5_0.5} and \ref{fig:1.0_0.5}), the system exhibits the expected classical-like behavior: the maximum value of the QFI is strictly achieved in the fermionic limit ($M=1$). 
In this regime, the chemical potential for fermions is much higher than for states allowing multiple occupancy. 
This Fermi pressure prevents particles from condensing at the trap center, forcing them outward into high-energy shells with large angular momentum quantum numbers $m$. 
This spatial spread provides a significant metrological advantage; the Pauli exclusion principle effectively acts as a resource that populates the highly sensitive ``rim'' of the 2D harmonic trap.
\begin{figure}[!t]
	\centering
	\begin{subfigure}{0.48\textwidth}
		\centering
		\includegraphics[width=\linewidth]{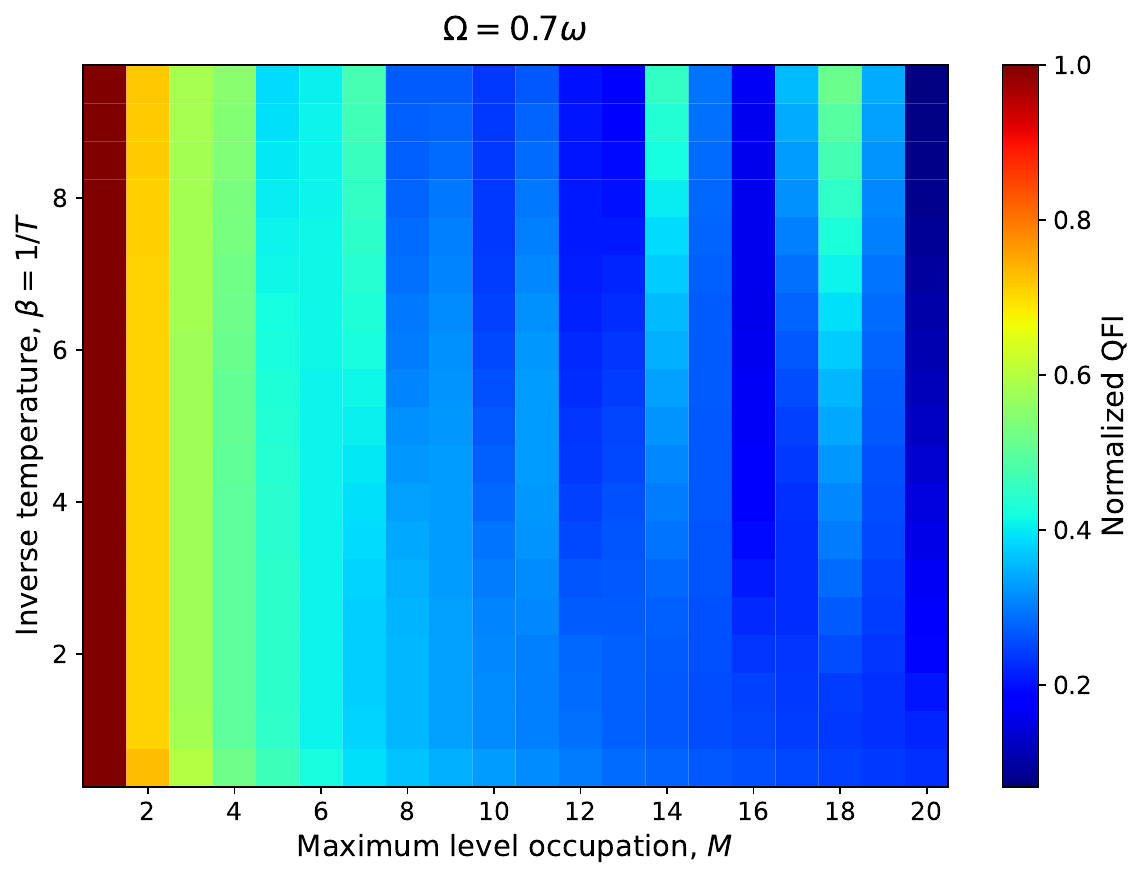}
		\caption{}
		\label{fig:qfi_omega_070}
	\end{subfigure}\hfill
	\begin{subfigure}{0.48\textwidth}
		\centering
		\includegraphics[width=\linewidth]{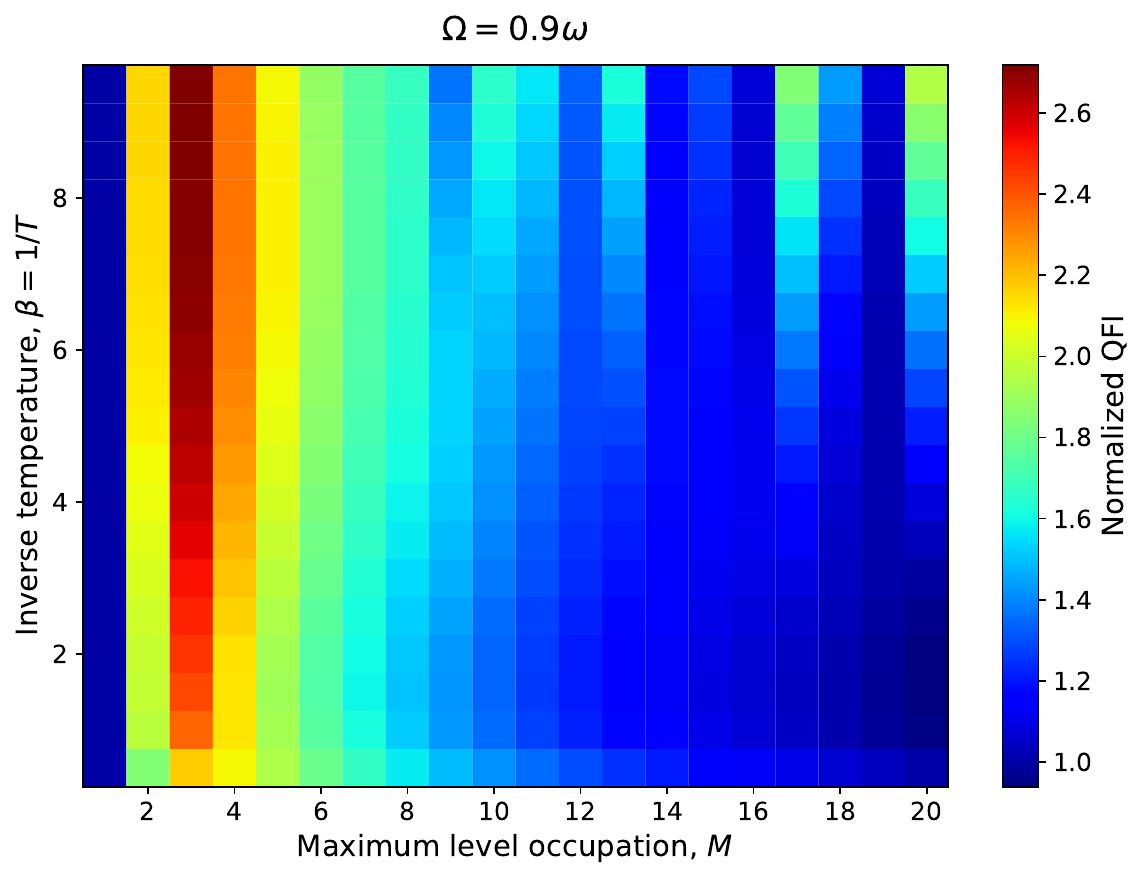}
		\caption{}
		\label{fig:qfi_omega_090}
	\end{subfigure}
	
	\bigskip
	\begin{subfigure}{0.48\textwidth}
		\centering
		\includegraphics[width=\linewidth]{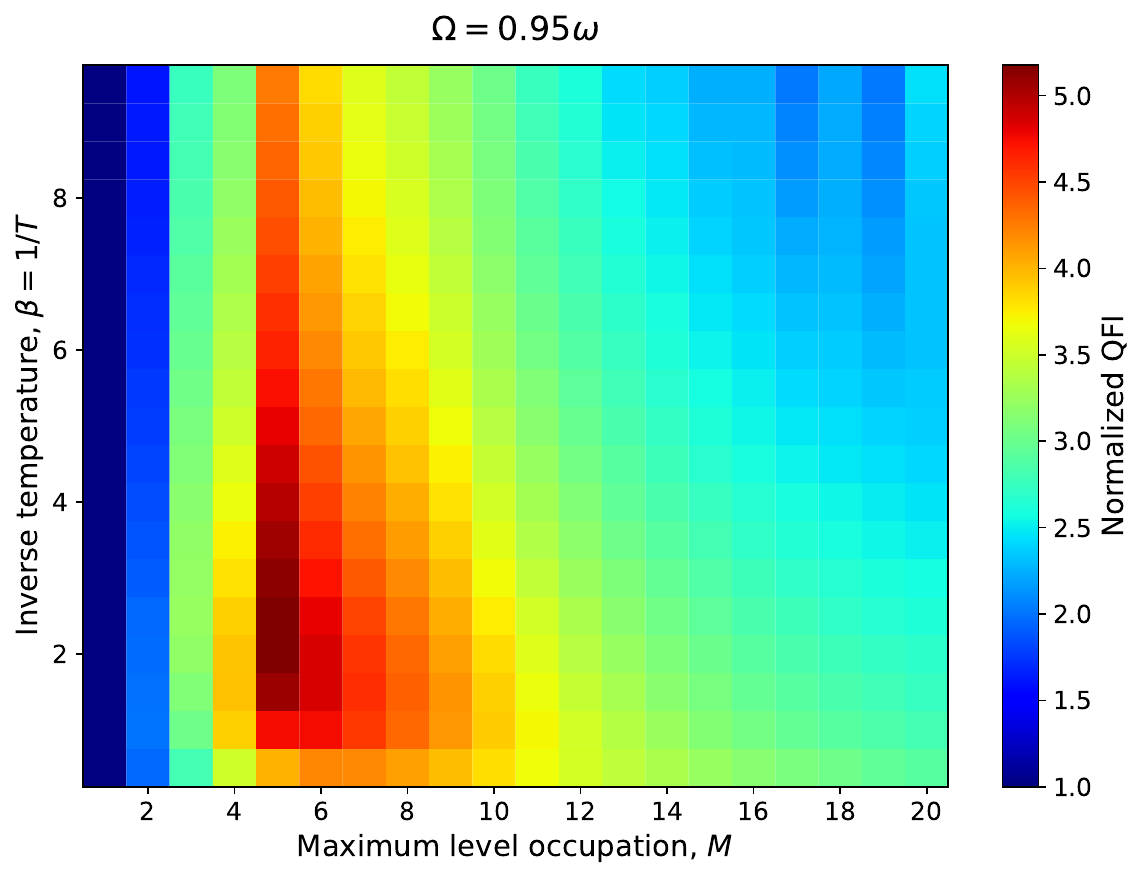}
		\caption{}
		\label{fig:qfi_omega_095}
	\end{subfigure}\hfill
	\begin{subfigure}{0.48\textwidth}
		\centering
		\includegraphics[width=\linewidth]{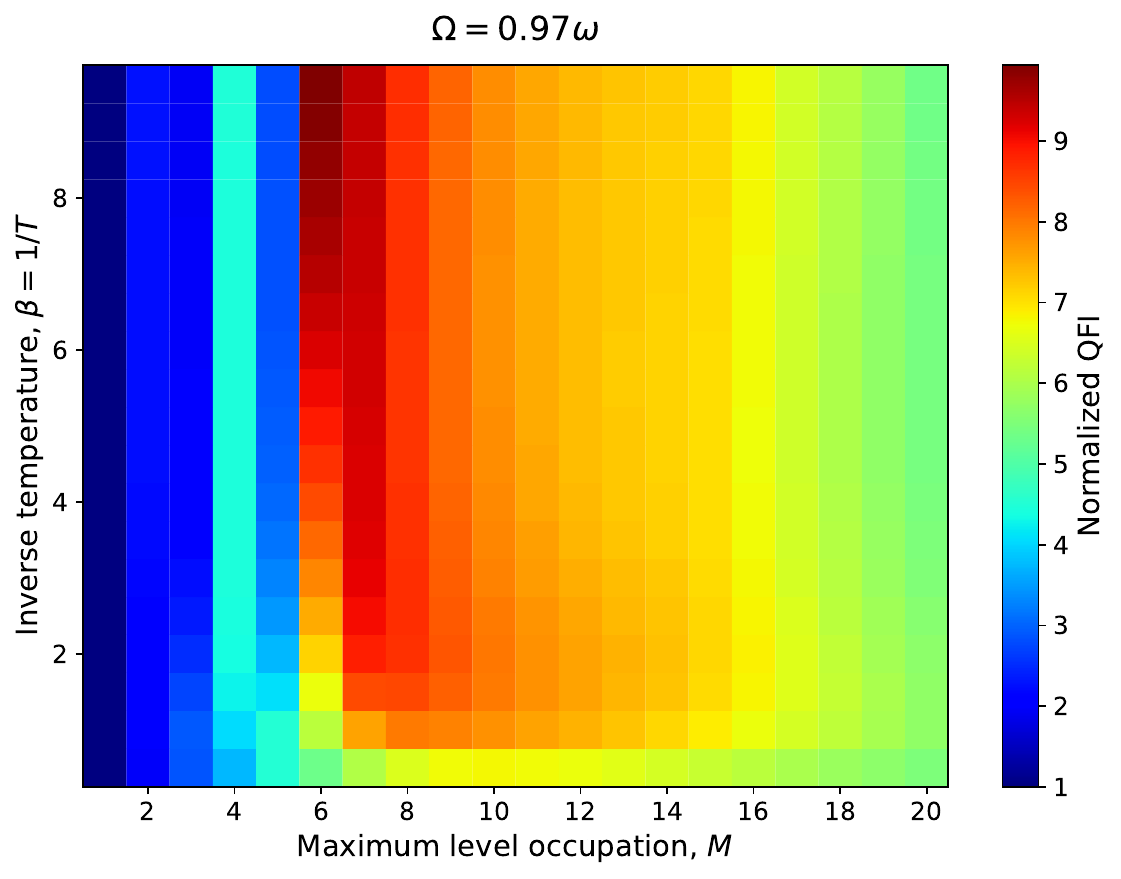}
		\caption{}
		\label{fig:qfi_omega_097}
	\end{subfigure}
	
	\caption{(Colour online) 
		Dependence of the QFI $\mathcal{F}_\Omega$ on the inverse temperature $\beta$ and the statistics parameter $M$ at various rotation frequencies $\Omega$.
	}
	\label{fig:fisher_omega}
\end{figure}

The temperature dependence of these highly rotating states is further detailed in figure~\ref{fig:fisher_omega}. 
For the extreme case of $\Omega = 0.97\omega$ (figure~\ref{fig:qfi_omega_097}), moving to lower temperatures (higher $\beta$) causes a sharp increase in the QFI, peaking heavily at intermediate statistics $M \approx 6$--8.

However, at lower temperatures (e.g., $\beta=1.0$, figure~\ref{fig:1.0_0.5}), this decay is not strictly monotonous. 
One can clearly observe distinct, non-monotonous ripples and local peaks in the QFI at higher values of $M$. 
These features are a direct manifestation of the discrete shell structure of the two-dimensional oscillator system. 
As the occupation cap $M$ is incrementally relaxed, the chemical potential shifts. 
When it perfectly aligns with a high-degeneracy energy manifold, the thermal occupation fluctuations $\mathrm{Var}(n_\alpha)$ for those specific modes are collectively maximized, producing small resonant spikes in the overall sensitivity.

\subsection{The fast-rotation regime}

As the rotation frequency approaches the harmonic trap frequency, the metrological hierarchy undergoes a dramatic inversion. 
In this limit, the outward centrifugal potential counteracts the harmonic confinement, flattening the effective potential. 
The energy levels $\epsilon_{n_r, m}$ become nearly degenerate, particularly for states with high angular momentum, forming the Lowest Landau Level (LLL) regime.

In this flattened landscape, the QFI maximum shifts away from the fermionic limit into the domain of intermediate Gentile statistics. 
For instance, at $\Omega = 0.95\omega$ (figure~\ref{fig:0.5_0.95} and \ref{fig:1.0_0.95}), the largest value of $\mathcal{F}_\Omega$ is achieved at $M \approx 5$--6.

This shift is comprehensively mapped in figure~\ref{fig:fisher_fix_beta}, which displays the colormap of the QFI across $\Omega$ and $M$ for two different temperatures. 
At both high ($\beta=0.5$) and low ($\beta=2.0$) temperatures, the peak of metrological sensitivity shifts to larger $M$ values as $\Omega \to \omega$. 
Note that lower temperatures ($\beta=2.0$) yield much higher absolute QFI values, as thermal noise is suppressed, allowing the quantum structural fluctuations to dominate.

This behavior indicates a unique ``metrological optimum''. 
While fermions ($M=1$) are highly constrained by the ``one-particle-per-state'' rigid locking, and pure bosons ($M \to \infty$) tend to condense into the lowest state with minimized variance, the intermediate Gentile states maintain a high degree of population flexibility. 
This optimal configuration allows for massive statistical fluctuations across the near-degenerate energy levels. 
This maximized variance in the total angular momentum $\hat{L}_z$ transforms the intermediate fractional gas into a hypersensitive rotation sensor, far outperforming standard non-interacting Fermi or Bose gases.

{%
While a direct physical mapping remains phenomenological, we hypothesize that this optimum broadly reflects systems governed by moderate occupancy constraints. Qualitatively, this suggests a regime of intermediate interaction penalties, such as moderately repulsive bosons that avoid both complete condensation and rigid spatial locking \cite{Bloch2008} or localized spin-$S$ magnon systems restricted by a finite occupation maximum of $M=2S$ \cite{Dai2009}.
}

{%
In real physical systems with finite interaction penalties, the occupancy constraint manifests as a ``soft'' exponential cutoff rather than a strict mathematical limit given by $M$. As the QFI is driven by the maximization of occupation number variance $\mathrm{Var}(n_\alpha)$, relaxing the hard cutoff permits even larger statistical fluctuations around the boundary $M$. Therefore, realistic soft cutoffs will robustly maintain, and probably enhance, the predicted metrological optimum.
}

{
It is worth noting that in the extreme fast-rotation limit ($\Omega \to \omega$), the purely harmonic trap flattens, making the gas highly unstable. 
In experiments, such instabilities are conventionally mitigated by introducing a weak positive anharmonicity, typically a quartic term $V_{\rm anh}(r) = \lambda r^4$ \cite{Bretin2004,Fetter2009}. Such a weak perturbation prevents vast spatial expansion,  at the same time successfully preserving the highly sensitive energy landscape required for optimal quantum rotation sensing.
}

\section{Conclusions}
\label{sec:Conclusions}

In this work, we investigated the metrological potential of rotating quantum gases governed by intermediate Gentile statistics. 
By exploiting the spatial isotropy of the harmonic trapping potential, which ensures the commutation of the stationary Hamiltonian and the angular momentum operator ($[\hat{H}_{0},\hat{L}_{z}]=0$), we demonstrated that the Quantum Fisher Information simplifies significantly. 
Rather than requiring a complex double-sum over off-diagonal transitions \cite{Hauke2016}, the quantum sensitivity to uniform rotation reduces entirely to the classical statistical fluctuations of the thermal ensemble: $\mathcal{F}_{\Omega}=\beta^{2}\mathrm{Var}(\hat{L}_{z})$.

Applying this rigorous metrological metric to systems with a constrained maximum occupancy~$M$, we mapped the rotation sensitivity across a wide parameter space of temperatures and rotation frequencies. 
Our numerical results reveal a fundamental inversion in the metrological hierarchy as the system transitions from a slow-rotation regime to a fast-rotation regime.

At low rotation frequencies, the sensitivity of the system is maximized by strict fermions ($M=1$). 
The Pauli exclusion principle acts as a spatial resource, leveraging the ``Fermi pressure'' to push particles into high-angular-momentum states at the edge of the trap. 
However, as the rotation frequency approaches the harmonic trapping frequency ($\Omega \to \omega$), the centrifugal forces flatten the effective potential, leading to massive macroscopic degeneracy in the Lowest Landau Level.

In this fast-rotation limit, intermediate Gentile statistics significantly outperforms both standard fermions and pure bosons. 
We identified a distinct ``metrological optimum'' --- particularly pronounced at low temperatures --- where intermediate occupation constraints (e.g., $M \approx 6$--8 for extreme rotation) provide an optimal balance. 
These intermediate states avoid the rigid locking of the Fermi surface and the variance-minimizing condensation of bosons, thereby maximizing thermal population fluctuations across the nearly degenerate energy levels.

These findings carry significant implications for the design of high-precision quantum gyroscopes. 
Since Gentile statistics serves as an effective phenomenological model for bosons or fermions subject to repulsive interactions or geometric constraints, our results suggest that carefully engineered interacting many-body systems could be tuned to this metrological optimum. 
Exploiting these intermediate statistical regimes could unlock rotational sensitivities orders of magnitude higher than those achievable with standard non-interacting quantum gases.

\section*{Data availability}
All data supporting the findings of this study have been deposited in Zenodo~\cite{Zenodo}.

\section*{Declaration of Generative AI}
The authors acknowledge the use of Gemini (Google) for English language and grammar editing, as well as stylistic refinement.
Both authors have reviewed, verified, and approved the final text and take full responsibility for the integrity of the work.

\section*{Acknowledgment}
This work was partially supported by grant No. 0126U002265 from the Ministry of Education and Science of Ukraine.

\bibliographystyle{cmpj}
\bibliography{qfi}

\ukrainianpart

\title{Квантова інформація Фішера в системах із дробовою статистикою під впливом обертання}
\author{А. Ровенчак, Н. Михайлишин}
\address{
Кафедра теоретичної фiзики iменi професора Iвана Вакарчука, Львiвський нацiональний унiверситет iменi Iвана Франка, вул.~Драгоманова, 12, 79005, Львiв, Україна
}

\makeukrtitle

\begin{abstract}
\tolerance=3000%
Ми досліджуємо метрологічний потенціал квантових газів, які описуються проміжною статистикою Джентіле, як сенсорів обертання.
Використовуючи просторову ізотропію гармонічної пастки, ми показуємо, що квантова інформація Фішера для рівномірного обертання повністю зводиться до теплової дисперсії повного кутового моменту. 
Досліджуючи системи з обмеженою максимальною заселеністю станів, ми з'ясували, що за повільного обертання звичайні ферміони максимізують чутливість вимірювань завдяки просторовому розширенню, зумовленому принципом заборони Паулі. 
Однак, у режимі швидкого обертання, коли відцентрові сили згладжують потенціал пастки, виникає масштабне макроскопічне виродження.
У цій границі виникає метрологічний резонанс, за якого проміжна статистика значно перевершує як стандартні ферміони, так і чисті бозони завдяки максимізації флюктуацій заселеності на майже вироджених енергетичних рівнях. 
Отримані результати підкреслюють перспективність використання штучно сконструйованих багаточастинкових систем із взаємодією як високочутливих квантових гіроскопів.
\keywords квантова інформація Фішера,
квантова метрологія,
квантова статистична механіка,
атоми в пастках

\end{abstract}

\end{document}